\documentclass[10pt,twocolumn]{article}

\usepackage[margin=1in,top=0.9in,bottom=0.9in]{geometry}
\usepackage{amsmath,amssymb}
\usepackage{graphicx}
\usepackage{booktabs}
\usepackage{caption}
\usepackage{subcaption}
\usepackage{float}
\usepackage{hyperref}
\usepackage{cite}
\usepackage[protrusion=false]{microtype}
\usepackage{parskip}
\usepackage{titlesec}
\usepackage{abstract}
\usepackage{fancyhdr}
\usepackage{adjustbox}
\usepackage{array}
\usepackage{tabularx}
\usepackage{multirow}
\usepackage{arydshln}
\usepackage{enumitem}
\usepackage{authblk}
\usepackage{setspace}
\usepackage{balance}
\usepackage{xcolor} % Required for colorbox

\titleformat{\section}{\normalfont\bfseries\normalsize}{\Roman{section}.}{0.5em}{}
\titleformat{\subsection}{\normalfont\itshape\normalsize}
{\Alph{subsection}.}{0.5em}{}

\titleformat{\subsubsection}{\normalfont\itshape\normalsize}{\arabic{subsubsection}.}{0.5em}{}

\titlespacing{\section}{0pt}{8pt}{4pt}
\titlespacing{\subsection}{0pt}{6pt}{3pt}
\titlespacing{\subsubsection}{0pt}{4pt}{2pt}

\renewenvironment{abstract}{%
  \begin{center}\small\textbf{Abstract}\end{center}%
  \begin{quotation}\small\noindent}{%
  \end{quotation}}

\graphicspath{
  {../experiments/aircraftverse/sample_outputs/figures/}
  {../experiments/sri_new_designs/sample_outputs/figures/}
  {figures}
}

\begin{document}

% ---- Title block ------------------------------------------------------------
\twocolumn[{%
\begin{center}
  {\large\bfseries Topological Precariousness Index: Identifying Structurally Fragile Architectures at Design Time Using May–Wigner Stability Theory %Architectural Precariousness Measure: A Topological Framework\\ for Identifying Precursory Behavior in Cyber-Physical System Designs
  }\\[8pt]

 {\normalsize
Rashika Sugganahalli Natesh Babu\textsuperscript{1,*},
Roshanak Nilchiani\textsuperscript{2},
Pedro Sequeira\textsuperscript{3},
Sam Austin\textsuperscript{4},
and Brian McCoy\textsuperscript{5}
}\\[6pt]

{\small
\textsuperscript{1} PhD Candidate, Department of Systems Engineering, Stevens Institute of Technology, Hoboken, NJ, USA\\
\textsuperscript{2} Associate Professor, Department of Systems Engineering, Stevens Institute of Technology, Hoboken, NJ, USA\\
\textsuperscript{3} Sr. Computer Scientist, SRI International, Artificial Intelligence Center, Menlo Park, CA, USA \\
\textsuperscript{4} Research Engineer, SRI International, Advanced Technology \& Systems Division, Menlo Park, CA, USA \\
\textsuperscript{5} Manager, Research Engineer, SRI International, Advanced Technology \& Systems Division, Menlo Park, CA, USA 
}\\[4pt]

%{\small
%Complexity-aware Hierarchical Optimization for Robust Design (CHORD), DARPA TTO
%}\\[4pt]

{\small
\textsuperscript{*} Corresponding author: 
\textit{rsuggana@stevens.edu}
}
\end{center}

\begin{abstract}
%The design phase is where architectural fragility is created, yet it is also where fragility is least visible. The structural fragility of Cyber-physical system designs is not captured by conventional performance metrics: a design that satisfies all mission requirementsmay simultaneously reside near a topological tipping point at which a small perturbation in system connectivity cascades into widespread failure. 
The design phase is where architectural fragility is created, yet conventional performance metrics for cyber-physical systems cannot reveal it: a design that satisfies all mission requirements may simultaneously reside near a topological tipping point at which a small perturbation in system connectivity cascades into widespread failure. This paper introduces the Topological Precariousness Index (TPI), a scalar fragility measure
derived from May--Wigner random-matrix stability theory applied to the mechatronic dependency graph of a UAV design. TPI quantifies how close a design's graph topology lies to the critical connectivity threshold beyond which systemic
instability becomes probable, independently of nominal performance. We derive closed-form expressions for TPI from design-database primitives and validate the
framework across two large UAV datasets: the open AircraftVerse parametric dataset and designs produced by multi-objective genetic algorithm
optimization over a diverse mission space. Analysis of both datasets reveals that TPI is structurally orthogonal to all optimized performance dimensions, that
evolutionary optimization under performance pressure systematically suppresses topological diversity, and that the entire AircraftVerse design database is bounded
within a narrow precariousness band determined analytically by the near-tree topology constraint. A quadrant-based second-stage screening methodology is proposed
that combines TPI with performance scores to identify designs that are structurally precarious despite satisfying performance objectives, enabling risk-informed
architectural selection beyond what performance optimization alone can reveal.
\end{abstract}
\medskip
\noindent\textbf{Keywords:} architectural precariousness, May--Wigner theorem,
tipping point, topological precariousness index, UAV design, genetic algorithm,
systems engineering, feasibility polytope, fragility\\[12pt]
}]

% =============================================================================
\section{Introduction}
% =============================================================================

The design phase is where architectural fragility is created, yet it is also the phase
where fragility is least visible. Traditional design tradespace methods evaluate
candidate architectures against performance and cost, treating each design as a point
estimate at a nominal operating condition \cite{ross2004tradespace}. What these methods cannot reveal is whether
a design that satisfies all requirements is one small perturbation away from infeasibility
or collapse, whether its subsystems, once integrated, have so constrained each other
that the system has almost no room left to operate, adapt, or recover. A design can
appear entirely optimal and simultaneously be deeply fragile in its structure.
The two are not the same, and without an explicit fragility measure, they cannot be
distinguished at design time.

The May--Wigner theorem~\cite{may1972large,gardner1970connectance, allesina2012stability} provides a
principled entry point: a topology-based fragility criterion for engineered system architectures. Developed originally in community ecology, the theorem
establishes that a random dynamical system with $n$ interacting components,
connectance $C$, and average interaction strength $\sigma$ is stable if and only
if $\sigma\sqrt{nC} < 1$. The tipping boundary at $\sigma\sqrt{nC} = 1$ demarcates
the onset of cascading instability and provides a theoretically grounded fragility
ceiling applicable to any coupled system, ecological, physical, or engineered. In
the context of cyber-physical systems, $n$ is the number of subsystems, $C$ is
the interface graph density, and $\sigma$ is the average coupling strength across
interfaces~\cite{allesina2012stability}.

A design approaching the May--Wigner tipping boundary exhibits \emph{precursory
behavior}: its topological structure already encodes the structural signature of
impending fragility before any dynamic perturbation has occurred or any coupling
threshold has been crossed. Identifying designs that exhibit this precursory behavior
at the design phase, before interfaces are committed and platform resources are
allocated, is the central problem this paper addresses. The practical difficulty
is that precursory signatures are invisible in standard performance metrics; e.g., a design
that satisfies all thrust, endurance, and range requirements can simultaneously
be topologically close to the stability boundary.

We address this problem through the Topological Precariousness Index (TPI),
the first computable instantiation of the Architectural Precariousness Measure (APM) framework, scoped to the physical connectivity layer of the interface graph and grounded in the May--Wigner stability criterion. TPI requires only the
interface graph topology, the number of subsystems $n$ and the number of physical
connections $m$, and delivers a fragility score on a theoretically grounded scale.
It operates as a second-stage discriminator within design tradespace workflows:
applied after performance-based optimization has identified a candidate set, TPI
reveals which candidate designs carry hidden structural risk that nominal performance
screening cannot detect.

This paper makes four contributions. First, we establish the theoretical connection
between the May--Wigner stability boundary and the concept of precursory behavior
in engineered system architectures. Second, we formalize TPI as the first computable instantiation of the APM framework, restricted to the physical connectivity layer, and demonstrate its application as a second-stage discriminator in a design tradespace workflow. Third, we validate TPI against AircraftVerse~\cite{cobb2023aircraftverse}, a dataset of 27,714 UAV designs generated by expert-informed probabilistic sampling over a parametric design space, with structural heuristics enforced during generation and a transformer-based airworthiness classifier applied as a post-filter. We establish that topological precariousness is orthogonal to all nominal performance dimensions. Fourth, we apply TPI to
40,000 UAV designs generated by mission-driven Genetic Algorithm Optimization,
demonstrating that the mission-level topological safety profile is a direct consequence
of the generation process rather than of individual design choices.

% =============================================================================
\section{Background and Theoretical Framework}
% =============================================================================

\subsection{The May--Wigner Stability Theorem}

May~\cite{may1972large} showed, building on earlier work by Gardner and
Ashby~\cite{gardner1970connectance} and using Wigner's semicircle
law~\cite{wigner1958distribution}, that the probability of a large random
dynamical system being stable decreases rapidly as system size, connectance,
or average interaction strength increases. The critical condition for stability
is:
\begin{equation}
  \sigma\sqrt{nC} < 1,
  \label{eq:may-wigner}
\end{equation}
where $n$ is the number of species (or subsystems), $C$ is the connectance
(fraction of possible pairwise connections that are realized), and $\sigma$ is
the standard deviation of interaction coefficients drawn from a random distribution.
At the equality $\sigma\sqrt{nC} = 1$, the system sits at the tipping boundary:
the largest eigenvalue of the community matrix transitions from negative to
positive, and stability gives way to cascading instability. Allesina and Tang~\cite{allesina2012stability} subsequently refined this result by deriving stability criteria for structured interaction classes, showing that interaction type — not merely density — determines the precise stability boundary; the present work operates at the topological layer where interaction type is not yet specified, so TPI represents the random-interaction case of the May--Wigner criterion. 

For engineered systems, the connectance $C$ is the interface graph density
$\rho = 2m/[n(n-1)]$, where $m$ is the number of physical interface connections
and $n$ is the number of subsystems. Under the topological special case of uniform
coupling strength $\sigma$, the critical coupling coefficient at which the system
reaches the May--Wigner boundary is:
\begin{equation}
  \sigma_{\mathrm{critical}} = \frac{1}{\sqrt{n \cdot \rho}}.
  \label{eq:sigma-crit}
\end{equation}
Designs with small $\sigma_{\mathrm{critical}}$ are architecturally fragile: even
weak coupling would push them past the tipping point. Designs with large
$\sigma_{\mathrm{critical}}$ retain structural slack. This provides a precariousness
ranking from topology alone.

\subsection{Precursory Behavior in Engineered Architectures}

In this work, \emph{precursory behavior} refers to the structural condition in which
an architecture's topological coupling already encodes the signature of proximity to
the May--Wigner tipping boundary, independent of whether the actual interface coupling
strengths have yet reached that boundary. A precursory design is one in which the
topological budget consumed by architectural coupling ($1 - \sigma_{\mathrm{critical}}$)
is large relative to the available coupling slack, so that realistically achievable
coupling perturbations, arising from manufacturing variation, environmental drift,
or operational evolution, suffice to push the system past the stability threshold.

This notion of precursory behavior is directly analogous to precursory phenomena
in geophysics and ecology: measurable signatures in the system's static structure
that precede and predict dynamic failure~\cite{scheffer2009early}. In engineered systems, graph energy has been examined in relation to measuring resilience near tipping points~\cite{edwards2024graph}. In the context of system design, identifying precursory architectures at design time is practically advantageous
because: (i) architectural decisions are cheapest to change during design; (ii)
topological structure is available from design records without requiring dynamic
simulation; and (iii) a topological screening pass over large tradespaces is
computationally inexpensive compared to full physics simulation of each candidate design.

The connection to the May--Wigner framework is direct: Eq.~\eqref{eq:may-wigner}
defines the tipping boundary; Eq.~\eqref{eq:sigma-crit} defines the available
coupling budget; and TPI (Section~\ref{sec:tpi}) measures the fraction of that
budget already consumed by topology. Architectures with high TPI are, by definition,
exhibiting precursory behavior. This topology-resilience relationship is not domain-specific: Gao, Barzel, and 	Barab\'asi~\cite{gao2016universal} showed that network density, heterogeneity, and symmetry together
determine the resilience of complex systems. The direction of the density effect depends on the interaction dynamics; TPI follows the random-interaction case of the May--Wigner criterion.

The precariousness framework draws parallel support from three convergent theoretical
traditions. In multivariable control theory~\cite{zames1966input, doyle1982analysis}, the structured
singular value $\mu$ measures the smallest structured perturbation that destabilizes
a closed-loop system; the volume of the stabilizing set contracted by off-diagonal
coupling is the control-theoretic analog of the feasibility polytope. In the APM framework, node-level precariousness manifests as three failure signatures: \emph{low combinability} (a subsystem’s feasible operating range shrinks under coupling, reducing integration options), \emph{low flexibility} (the subsystem cannot adjust to perturbations without violating interface constraints), and \emph{low diversity} (the subsystem’s contribution to the joint feasibility space collapses, eliminating architectural variety)~\cite{rebout2021measuring}. In non-equilibrium thermodynamics~\cite{prigogine1978time,gallavotti1995dynamical}, every dissipative interface contracts the available phase space; the thermodynamic entropy production at each interface independently recovers the same three failure signatures, providing a convergent derivation of the precariousness condition. We argue that the fact that three distinct theoretical traditions
independently arrive at the same structural condition as the signature of fragility
supports the validity of the May--Wigner framework as a precariousness criterion for
engineered systems.

\subsection{The Topological Precariousness Index}
\label{sec:tpi}

The Topological Precariousness Index is defined as the fraction of the critical
coupling budget consumed by the architecture's topological structure:
\begin{equation}
  \mathrm{TPI} = 1 - \sigma_{\mathrm{critical}} = 1 - \frac{1}{\sqrt{n \cdot \rho}},
  \label{eq:tpi}
\end{equation}
where $n$ is the number of subsystems (graph nodes), $m$ is the number of physical
interface connections (graph edges), and $\rho = 2m/[n(n-1)]$ is the graph density.
TPI increases as either $n$ or $\rho$ increases, capturing the empirical observation
that larger, more densely connected designs are closer to the tipping boundary even
if their individual coupling strengths are modest. TPI $= 0$ corresponds to a
maximally sparse design; TPI $\rightarrow 1$ corresponds to a design at the tipping
boundary under any nonzero uniform coupling.

TPI is the topological special case of the more general Architectural Precariousness
Measure, which operates on the full multi-layer Architectural Flow Multiplex
(AFM)~\cite{kivela2014multilayer}. The AFM encodes material, energy, information,
and structural flows as separate network layers, each with its own Laplacian $L_k$
and flow-type weight $w_k$. The aggregate Laplacian is:
\begin{equation}
  L_{\mathrm{agg}} = \sum_k w_k L_k.
  \label{eq:agg-laplacian}
\end{equation}
When only one layer is observed (as is the case for both databases analyzed in this
paper), $L_{\mathrm{agg}}$ reduces to the single-layer Laplacian of the physical
connectivity graph, and the resulting TPI is a lower bound on the true architectural
precariousness. It will not certify a precarious architecture as safe, but it will
understate the severity of fragility in designs where non-physical coupling is
the dominant fragility driver.

% =============================================================================
\section{TPI in Design: Framework and Workflow}
\label{sec:tpi-design}
% =============================================================================
The APM framework defines the full theoretical architecture within which TPI operates. This section presents the framework in sufficient generality to establish TPI’s position within it; computation of the full multi-layer APM is deferred to future work where multi-layer coupling data are available.

\subsection{The Feasibility Polytope and Architectural Coupling Ratio}

Each subsystem $i$ in an $n$-subsystem architecture has a local feasibility set
$\Omega_i$: the set of operating conditions under which it functions as designed.
The uncoupled joint feasibility set is the Cartesian product:
\begin{equation}
  \Omega_{\mathrm{free}} = \Omega_1 \times \Omega_2 \times \cdots \times \Omega_n.
  \label{eq:omega-free}
\end{equation}
When subsystems are integrated through physical, energetic, and informational
interfaces, each interface introduces coupling constraints of the form $C \cdot x \leq b$,
restricting the joint operating space:
\begin{equation}
  \Omega_{\mathrm{integrated}} = \Omega_{\mathrm{free}} \cap \{x : C \cdot x \leq b\}.
  \label{eq:omega-integrated}
\end{equation}
The Architectural Coupling Ratio (ACR) measures the fractional volume retained
after integration:
\begin{equation}
  \mathrm{ACR} = \frac{\mathrm{Vol}(\Omega_{\mathrm{integrated}})}{\prod_i \mathrm{Vol}(\Omega_i)}.
  \label{eq:acr}
\end{equation}
ACR $\in [0,1]$ for coupling constraints; ACR $> 1$ can arise in rare cases of
synergistic coupling where coordinated interfaces create emergent feasibility.
Four architectural integration regimes emerge from the ACR value (Table~\ref{tab:acr}).

Architectural precariousness is defined both as a magnitude and as a sensitivity:
\begin{align}
  \mathrm{AP}_{\mathrm{magnitude}} &= 1 - \mathrm{ACR}, \label{eq:ap-mag}\\
  \mathrm{AP}_{\mathrm{sensitivity}} &= -\left.\frac{\partial(\mathrm{ACR})}{\partial \varepsilon}\right|_{\varepsilon=0}, \label{eq:ap-sens}
\end{align}
where $\varepsilon$ is a perturbation to the interface coupling parameters.
A design approaching the tipping threshold is characterized by both low ACR and
high $\mathrm{AP}_{\mathrm{sensitivity}}$: the envelope is already small and
will collapse rapidly under the next perturbation.

\begin{table}[H]
\centering
\caption{Architectural integration regimes defined by ACR.}
\label{tab:acr}
\small
\begin{tabular}{p{1.5cm}p{0.9cm}p{4.5cm}}
\toprule
\textbf{Regime} & \textbf{ACR} & \textbf{Interpretation}\\
\midrule
Expansion & $>1$ & Synergistic interfaces create emergent feasibility\\
Preservation & $\approx 1$ & Integration benign; interfaces are neutral\\
Restriction & $<1$ & Coupling progressively shrinks the feasible space\\
Collapse & $\to 0$ & Feasibility envelope collapses under small perturbations\\
\bottomrule
\end{tabular}
\end{table}

\subsection{Fragility Tier Classification}
TPI measures the fraction of the critical coupling budget consumed by the
architecture's topological structure. Five fragility tiers partition the TPI
scale by the structural risk implied by that fraction (Table~\ref{tab:tiers}).

The tier boundaries are set as explicit modeling parameters grounded in the
May--Wigner criterion rather than empirically measured thresholds.
The \emph{Preservation} tier ($\mathrm{TPI} \leq 0.30$, $\sigma_{\mathrm{critical}}
\geq 0.70$) covers architectures that retain at least 70\% of their critical
coupling budget; at this margin, realistic interface perturbations arising from
manufacturing variation or operational drift are unlikely to reach the tipping
boundary. The \emph{Precarious} tier ($0.30 \leq \mathrm{TPI} < 0.70$,
$0.30 \leq \sigma_{\mathrm{critical}} < 0.70$) covers architectures whose
remaining budget is non-trivially consumed: the system is not at the boundary,
but a moderate coupling perturbation suffices to cross it. The \emph{Critical}
tier ($0.70 \leq \mathrm{TPI} < 0.90$, $\sigma_{\mathrm{critical}} < 0.30$)
marks architectures where even weakly coupled interfaces suffice to reach the
May--Wigner boundary. The \emph{Collapse} tier ($\mathrm{TPI} \geq 0.90$)
corresponds to near-total consumption of the coupling budget; any nonzero
uniform coupling places the system past the stability threshold. Architectures
with $\mathrm{TPI} \leq 0$ are \emph{Stable}: their topological structure is
sufficiently sparse that $\sigma_{\mathrm{critical}} \geq 1$, and no physically
realizable uniform coupling can reach the tipping boundary.

We set the Precarious lower boundary at $\mathrm{TPI} = 0.30$, corresponding
to $\sigma_{\mathrm{critical}} = 0.70$, as a conservative screening threshold:
at this point the system retains 70\% of its critical coupling budget, providing
a margin against realistic mechatronic interface perturbations. Empirical
calibration of these tier boundaries against physical failure data across
multiple system classes is identified as a priority for future work.

%TPI values are mapped to five fragility tiers derived from the May--Wigner stability criterion (Table~\ref{tab:tiers}). The Precarious threshold at TPI $= 0.30$ corresponds to $\sigma_{\mathrm{critical}} = 0.70$, consistent with the upper limit of uniform coupling observed in selected UAV mechatronic systems; the Critical threshold at TPI $= 0.70$ corresponds to $\sigma_{\mathrm{critical}} = 0.30$, at which even weakly coupled interfaces suffice to cross the May--Wigner boundary.

\begin{table}[H]
\centering
\caption{Fragility tier thresholds derived from the May--Wigner criterion.}
\label{tab:tiers}
\small
\begin{tabular}{lll}
\toprule
\textbf{Tier} & \textbf{TPI range} & \textbf{$\sigma_\mathrm{critical}$ range}\\
\midrule
Stable       & $\leq 0.00$ & $\geq 1.00$\\
Preservation & $0.00$--$0.30$ & $0.70$--$1.00$\\
Precarious   & $0.30$--$0.70$ & $0.30$--$0.70$\\
Critical     & $0.70$--$0.90$ & $0.10$--$0.30$\\
Collapse     & $0.90$--$1.00$ & $0.00$--$0.10$\\
\bottomrule
\end{tabular}
\end{table}

\subsection{Design Tradespace Workflow}

TPI functions as a second-stage discriminator in a design tradespace workflow.
After performance-based optimization (e.g., Pareto frontier analysis) has
identified a candidate set of high-performing designs, TPI screening reveals
which candidate designs carry hidden structural risk. The decision logic is organized
around the joint performance--precariousness space, dividing the airworthy design
population into four quadrants using the dataset medians as split thresholds:
\emph{Optimal} (low TPI, high performance), \emph{Precarious Performer}
(high TPI, high performance), \emph{Stable Modest} (low TPI, low performance),
and \emph{Double Liability} (high TPI, low performance). The Precarious Performer
quadrant contains the primary architectural screening targets: designs that
nominal performance evaluation would accept but that carry measurable precursory
risk at the structural level.

\section{Design Datasets and Experimental Methodology}
\label{sec:datasets}

\subsection{AircraftVerse: A Probabilistic UAV Design Dataset}
\label{sec:av-dataset}
 
AircraftVerse~\cite{cobb2023aircraftverse} is an open dataset of 27,714 UAV designs
generated using an expert-informed probabilistic design framework. This framework samples
valid aircraft topologies and components uniformly at random while enforcing structural
heuristics, including limits of 12 wings and 16 propellers per design. A transformer-based classifier \cite{cobb2022uavdesign} trained on simulated performance subsequently filters
designs very unlikely to hover, improving the yield of physically viable designs without sacrificing structural diversity. Of the 27,714 designs, 7,690 (27.748\%) are
airworthy: they return strictly positive values for \emph{hover time}, \emph{maximum range}, and
\emph{maximum speed} under the AircraftVerse physics simulator.
 
For TPI computation, we extract the interface graph parameters $n$ and $m$ analytically
from each design's parametric tree representation using a recursive component-counting
procedure. The node count is:
\begin{equation}
  n = n_{\mathrm{base}} + b + n_{\mathrm{arm}},
  \label{eq:n}
\end{equation}
where $n_{\mathrm{base}} = 12$ accounts for the fuselage, hub, six onboard sensors,
orientation controller, battery controller, cargo, and cargo case; $b \in \{1,2\}$
is the battery count; and $n_{\mathrm{arm}}$ is the total contribution of arm segments
summed recursively across all nine segment types in the design space (\textit{PropArm,
AngledPropArm, WingArm, AngledWingArm, DoubleBendSegment, SidewaysBendSegment,
BranchSegment\_Sym, BranchSegment\_Asym, and CrossSegment}). The edge count follows
from the structural identity:
\begin{equation}
  m = n + k_{\mathrm{motors}} + b - 2,
  \label{eq:edges}
\end{equation}
where $k_{\mathrm{motors}}$ is the total motor interface count derived from the arm tree.
 
\subsection{Mission-Driven Genetic Algorithm Design Optimization}
\label{sec:ga}
 
To generate a diverse set of designs targeted at specific mission performance objectives,
we optimized UAV designs specified under the AircraftVerse domain~\cite{cobb2023aircraftverse}
against the three available criteria: \emph{hover time} (total stationary hover duration on a single charge,
in seconds), \emph{maximum speed} (peak forward flight speed, in m/s), and \emph{maximum distance}
(furthest range on a single charge, in meters).

\section{Genetic Algorithm-Based Design Optimization}

% \subsection{Design Optimization}

% In order to understand the impact of our topological structure analysis at design time, we optimized designs of UAVs using the AircraftVerse domain \cite{cobb2023aircraftverse}. Namely, designs are optimized against the following mission criteria: 
% %
% \begin{itemize}
%     \item \textbf{Hover time:} the total duration in seconds that the UAV can remain airborne on a single charge at a stationary hover.
%     \item \textbf{Maximum speed:} the UAV's peak forward flight speed in m/s.
%     \item \textbf{Maximum distance:} the furthest range in meters that the UAV can fly on a single charge.
% \end{itemize}

\subsection{Genetic Algorithms}

Design optimization takes place by iteratively modifying the types of components, subcomponents and their parameter values of a UAV for a particular mission, i.e., a target value for each criterion listed above. Given the very large and high-dimensional design exploration space, we opted for Genetic Algorithm (GA) \cite{eiben2015ga} as the design optimization method since it handles inherently nonlinear and nonconvex optimization, mixed discrete and continuous variables and expensive black-box evaluations through parallelization. Unlike GAs, classical gradient-based optimization methods require differentiability of objective w.r.t. design parameters and are highly susceptible to local minima. GA is a population-based stochastic optimization method inspired by biological evolution, where at each generation (epoch) we keep a population of candidate solutions and apply fitness-based selection followed by stochastic variation, and repeat the process for a number of generations.

We leverage the tree-like design representation in the AircraftVerse domain and define the following genetic operators for design modification:
\begin{itemize}
    \item \textbf{Random:} randomly generates a new design using the probabilistic programming approach described in \cite{cobb2023aircraftverse}.
    \item \textbf{Mutation:} randomly selects a subcomponent or parameter (mutation point) of a design, replacing it with a compatible randomly generated value.
    \item \textbf{Crossover:} randomly selects a compatible subcomponent or parameter (crossover point) from two parent designs, and swaps their values.
    \item \textbf{Repair:} randomly masks subcomponents or parameters of a design and then uses the \textit{AGENT} LLM model described in \cite{samplawski2025agent} to fill in (repair) the masked values.
\end{itemize}

Given that mission objectives are defined through multiple criteria, optimizing designs against a single fitness value, e.g., a weighted average over criteria, potentially leads to solutions that are operationally unacceptable while offering no visibility into alternative tradeoffs of different solutions. As such, we combine GAs with multiobjective optimization \cite{deb2001multiobjective}, using \emph{Pareto dominance} as the optimization criterion. Formally, let $\boldsymbol{f}(x)=\left(f_1(x),\ldots,f_m(x)\right)$ be an $m$-objective minimization problem. A solution, $x_1$, Pareto-dominates another, $x_2$, denoted $x_1 \prec x_2$, iff:
\begin{equation}
    f_i(x_1) \leq f_i(x_2), \forall i \in \{1,\ldots,m\},
\end{equation}
i.e., meaning that no objective for $x_1$ is worse than for $x_2$ and at least one objective is strictly better. This criterion allows identifying the \emph{Pareto front} of designs, i.e., the optimal set containing all non-dominated solutions in decision space, thus representing optimal trade-offs between conflicting objectives. In our experiments, we optimize designs whose performance closely matches the target mission criteria. Therefore, we use the following fitness function for each mission objective:
\begin{equation}
    f_i(x)=\frac{|\hat{y}_i(x)-y_i^*|}{\delta_i},
\end{equation}
where $\hat{y}_i(x)$ is the performance of design $x$ under objective $i$ predicted by the AGENT LLM model \cite{samplawski2025agent}, while $y_i^*$ is the mission specific target performance value. $\delta_i=\Delta q_{0.9}(y_i;\mathcal{D})=q_{0.95}(y_i;\mathcal{D})-q_{0.05}(y_i;\mathcal{D})$ is the fitness normalization factor, corresponding to the 90\% central distribution range of performance objective $i$, for all designs in the AircraftVerse dataset, $\mathcal{D}$. This fitness function allows for errors to be comparable along the objective space, making it easier to set thresholds for operational admissibility.

Furthermore, we use the Non-dominated Sorting Genetic Algorithm II (NSGA-II) \cite{deb2002nsga} to stratify a population into different dominance fronts using a crowding distance criterion that encourages diversity along fronts (diverse compromises), and an elitist mechanism that keeps the best individual designs during evolution. The advantage of this approach is that it allows inspecting the attainable tradeoffs for a given mission and apply preferences \textit{after} GA optimization, using our topological structural analysis criteria. 

\begin{figure*}[!tb]
    \centering
    \includegraphics[width=0.8\linewidth]{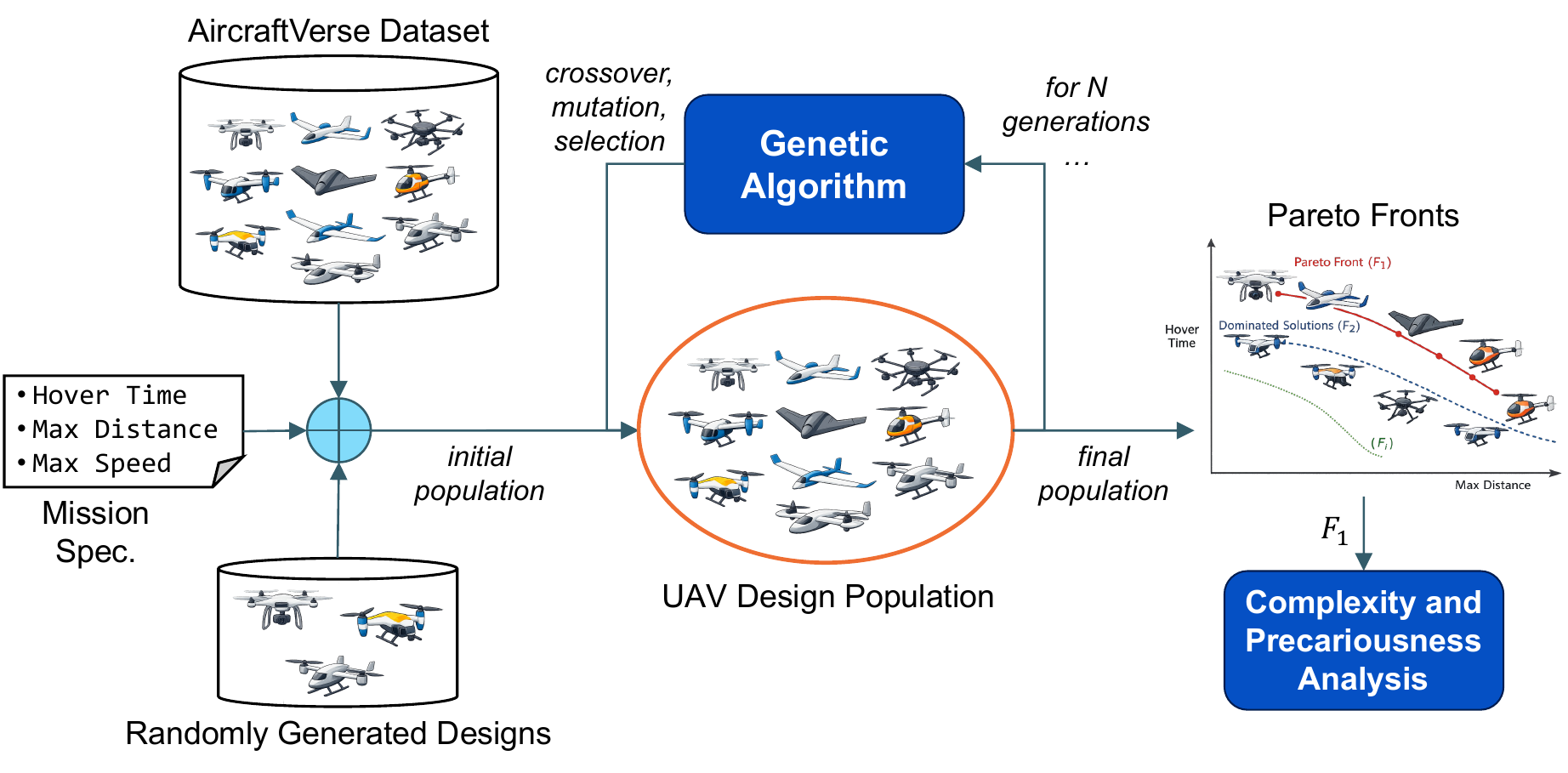}
    \caption{The pipeline for our GA approach to design optimization and complexity \& architectural precariousness  analysis.}
    \label{fig:ga_pipeline}
\end{figure*}

The pipeline of our GA-based design optimization procedure is illustrated in Fig.~\ref{fig:ga_pipeline}. As we can see, given a mission specification consisting of a set of target performance values (left), the initial GA population of size $P$ is composed by a set of randomly generated designs, and a set of designs selected from the AircraftVerse dataset using NSGA-II (warm-start). Then, for a number $N$ of generations, we first select pairs of designs using tournament selection based on inter-dominance and crowding distance (the parents) and use the crossover operator to produce offspring. We then mutate a random subset of the offspring and add a small set of new, randomly generated individuals. We evaluate all new designs, and apply the repair operator over the \emph{invalid} individuals, corresponding to designs that resulted in a null/unknown evaluation score. As mentioned earlier, for both evaluation and repair operations we use the AGENT LLM model \cite{samplawski2025agent}. We then select $P$ unique designs to form the next generation using NSGA-II. At the end of the GA evolutionary procedure, we analyze the resulting non-dominated solutions.

\subsection{Experiments}

To generate a dataset of diverse designs specifically targeted at different mission objectives amenable to our topological structure analysis, we randomly sampled $200$ mission specifications, with sampled target performance values bounded by the physics simulation-informed performance of designs in the AircraftVerse dataset. For each mission, we optimized designs as outlined in Fig.~\ref{fig:ga_pipeline} with a population size of $P=200$. For population initialization, we generated $0.5P$ random designs, and selected the remaining $0.5P$ designs from the AircraftVerse dataset. We then ran the GA procedure for $N=100$ generations, during which we generated $0.1P$ designs at random and $0.7P$ designs via crossover, where each design was mutated with a $25\%$ probability.

\subsection{Results}

\subsubsection{Dataset Comparison}

We first compare the characteristics of designs from the AircraftVerse dataset with the designs resulting from our GA optimization experiment for the different mission scenarios. We compare the two datasets along the following criteria:
\begin{itemize}
    \item \textbf{Length:} the number of nodes (subcomponents and parameters) in a design tree;
    \item \textbf{Depth:} the depth of a design tree from the root to the deepest leaf node;
    \item \textbf{Structural diversity:} the structural dissimilarity between two designs, measured as the complement of the Jaccard index (intersection over union) of their subcomponents ($[0, 1]$ range);
    \item \textbf{Numeric diversity:} the distance between two designs' parameters (tree leaves) using Gower distance, where for numeric parameters we apply the L1-norm, min-max scaled according to the AircraftVerse designs' parameters, and for categorical parameters we use equality comparison ($[0, 1]$ range).
\end{itemize}

\begin{table}[!ht]
    \centering
    \caption{Comparison between the AircraftVerse dataset and all designs in the last populations of the GA experiments. Results correspond to averages across all designs and their standard deviations.}
    \label{table:dataset_comp}
    \begin{adjustbox}{max width=\linewidth}
    \begin{tabular}{l r@{$\hspace{8pt}\pm$} r r@{$\hspace{8pt}\pm$} r}
        \toprule
        & \multicolumn{2}{c}{\textbf{AircraftVerse}}
        & \multicolumn{2}{c}{\textbf{Genetic Algo.}} \\
        \midrule
        \emph{Count} & \multicolumn{2}{r}{$27,714$} & \multicolumn{2}{r}{$40,000$} \\
        \hdashline
        \\[-0.9em]
        \emph{Length} & $48.97$ & $18.78$ & $33.90$ & $3.96$ \\
        \emph{Depth} & $4.75$ & $1.03$ & $4.08$ & $0.33$ \\
        \emph{Structural Div.} & $0.69$ & $0.25$ & $0.27$ & $0.31$ \\
        \emph{Numeric Div.} & $0.52$ & $0.34$ & $0.47$ & $0.24$ \\
        \bottomrule
    \end{tabular}
    \end{adjustbox}
\end{table}

The comparison across the different criteria is listed in Table~\ref{table:dataset_comp}. As we can see, the designs in the AircraftVerse dataset are, on average, longer (more components), have deeper nested components and are significantly more structurally diverse compared to designs resulting from GA optimization for the different missions. The main reason for this is that the AircraftVerse designs were generated at random with diversity in mind to allow downstream tasks such as building design classifiers, whereas GA optimizes designs for particular mission specifications. Furthermore, the AircraftVerse dataset includes many designs that are deemed as not airworthy, whereas we filter invalid designs during optimization. We observe that GA evolution favors simpler designs although we do not imposing any penalty for that, and that it leads to design specialization for each mission, meaning that the pairwise diversity for designs in the same population is very low, thus skewing the averages in Table~\ref{table:dataset_comp}. Nevertheless, here the GA dataset serves the purpose of validating our topological analysis formulation in designs that were optimized for specific mission targets, which helps inform on how such a framework can be incorporated in design optimization of cyberphysical systems in the future.

\subsubsection{GA Analysis}

\begin{figure*}[t]
    \centering
    \begin{subfigure}{0.32\textwidth}
        \centering
        \includegraphics[width=\linewidth]{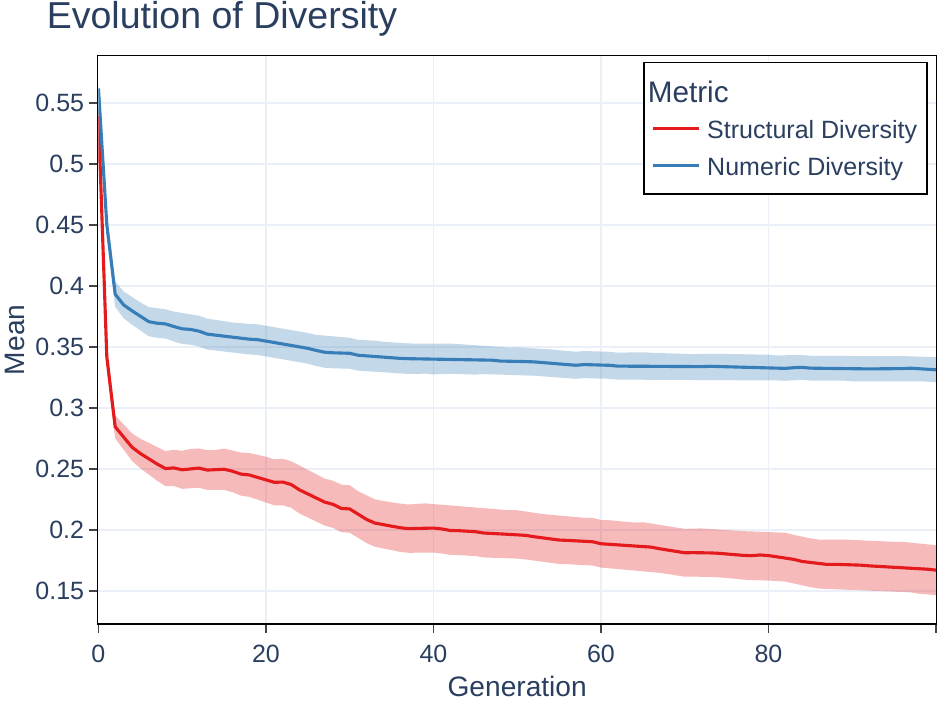}
        \caption{Diversity}
        \label{fig:evo_div}
    \end{subfigure}
    \hfill
    \begin{subfigure}{0.32\textwidth}
        \centering
        \includegraphics[width=\linewidth]{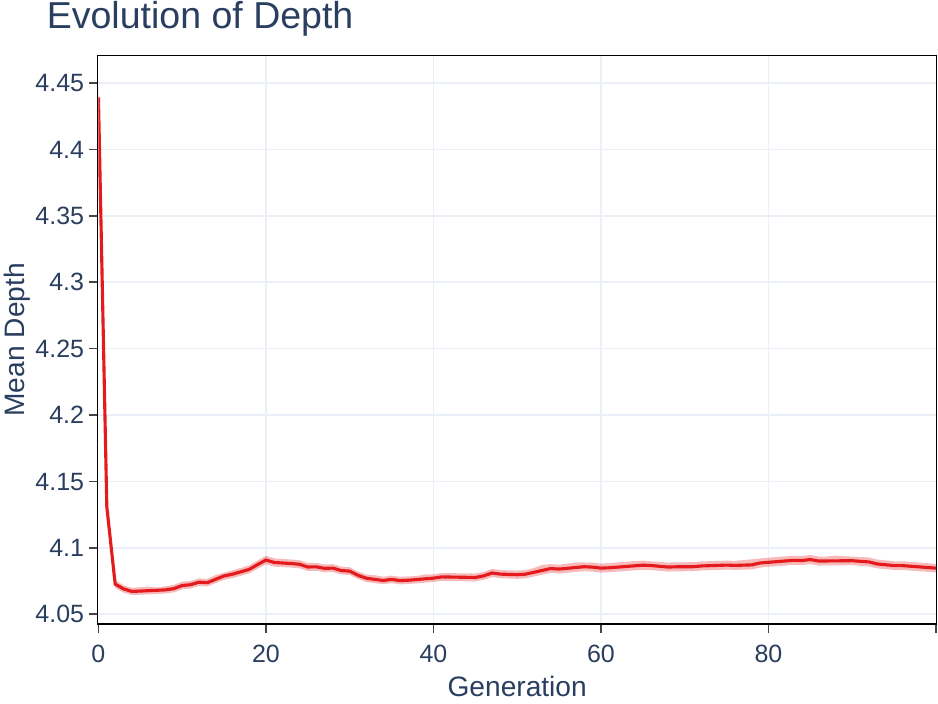}
        \caption{Depth}
        \label{fig:evo_depth}
    \end{subfigure}
    \hfill
    \begin{subfigure}{0.32\textwidth}
        \centering
        \includegraphics[width=\linewidth]{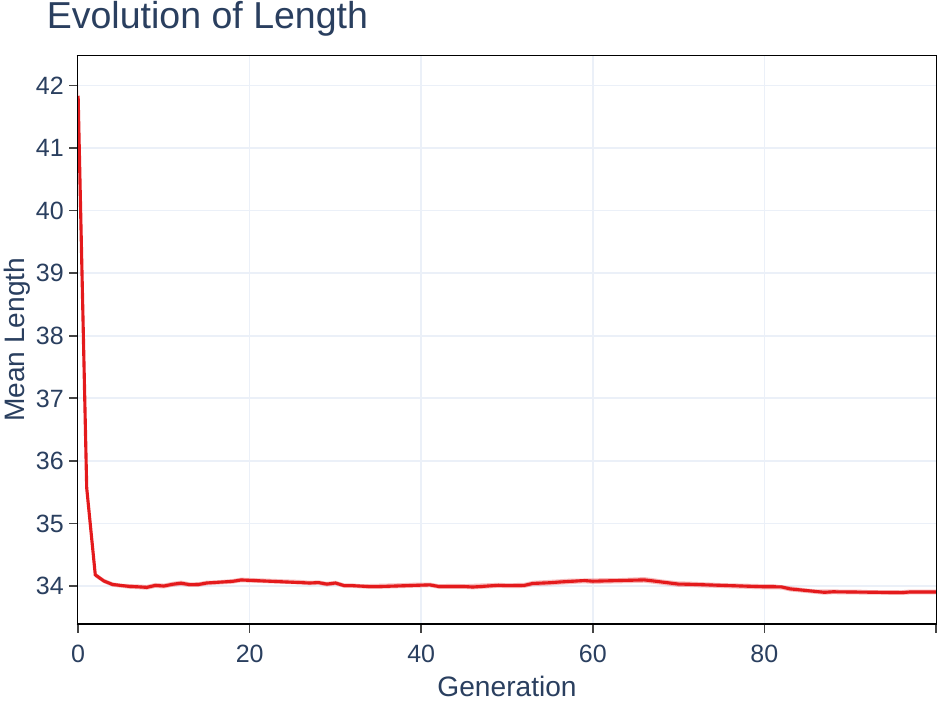}
        \caption{Length}
        \label{fig:evo_length}
    \end{subfigure}
    \caption{Evolution of population designs' characteristics across generations: (a) mean pairwise diversities; (b) mean design depth; (c) mean design length. Shaded areas correspond to the 95\% CI.}
    \label{fig:evo_pop_char}
\end{figure*}

Fig.~\ref{fig:evo_pop_char} shows the evolution of different characteristics of designs within each population over the course of GA evolution.%
\footnote{We note that Fig.~\ref{fig:evo_div} shows the mean pairwise diversities \emph{within} a population, averaged across all tested GA populations (for different mission specifications). This contrasts with the results in Table~\ref{table:dataset_comp} which shows averages over pairwise diversities between \emph{all} designs in the dataset.}
As we can see, population diversity decreases over time, with GA optimization favoring simpler designs across the mission space, converging to similar design trees (structure) over time. This is due to the way that the genetic operators and selection shape the population at each generation: the designs selected to generate the offspring probabilistically comprise the best individuals in the population, leading to designs that consist of small variations of their parents. On the other hand, repair and random generation leads to designs that are dominated by existing individuals, making it hard for diversity to emerge in new generations. The result is the convergence of designs into different types or families over the course of evolution, although we observe that for different mission specifications, different sets of such design families emerge.

\begin{figure}[!htb]
    \centering
    \includegraphics[width=0.9\linewidth]{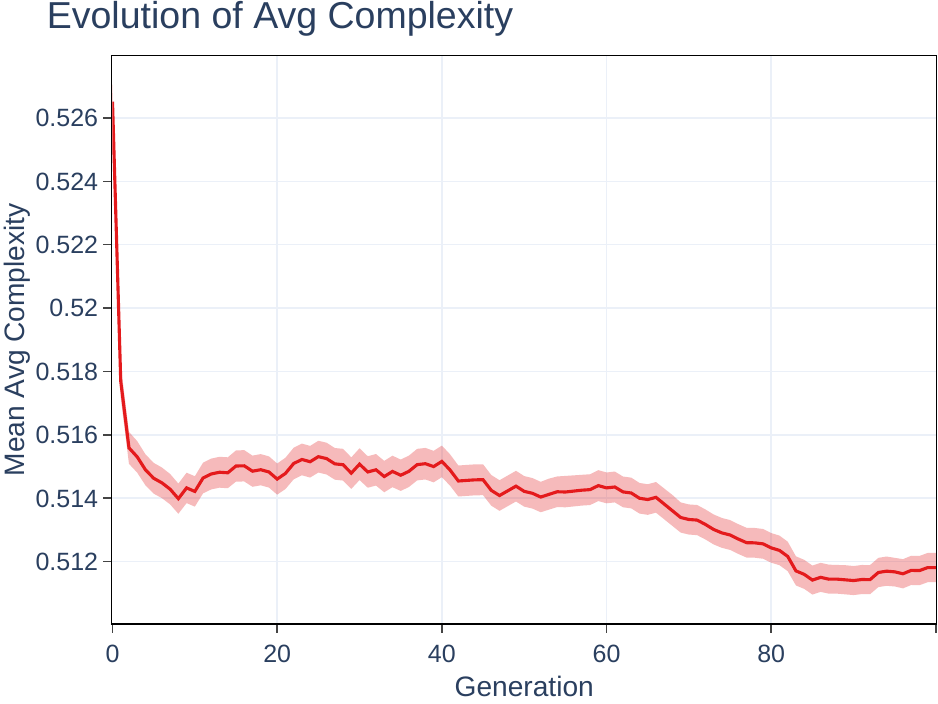}
    \caption{The mean evolution of fitness across generations. Shaded areas correspond to the 95\% CI.}
    \label{fig:evo_f1_fitness}
\end{figure}

Fig.~\ref{fig:evo_f1_fitness} shows the evolution of fitness of designs per objective (metric), averaged across the Pareto front ($F_1$) of all populations and sampled missions. In general, we see that GA optimizes designs toward the desired target performance metrics, discovering different trade-offs between the objective criteria. We note that the seemingly high average error margin ($\approx[0.1, 0.25]$) within the $F_1$ front of the last generation is due to the fact the best individuals under one criterion might not achieve the best performance for all other mission objectives, leading to \emph{design specialization}. 

% \begin{figure}[!htb]
%     \centering
%     \includegraphics[width=0.9\linewidth]{evolution_complexity_avg_complexity}
%     \caption{The mean evolution of complexity metrics across generations.}
%     \label{fig:evo_complexity}
% \end{figure}

%\newpage % Results sections

% =============================================================================
\section{Topological Precariousness Analysis}
\label{sec:results}
% =============================================================================
 
\subsection{AircraftVerse Dataset}
\label{sec:av-results}
 
Applying the recursive topology extraction procedure (Eqs.~\ref{eq:n}--\ref{eq:edges})
to all 27,714 AircraftVerse designs yields TPI values spanning $[0.3031,\,0.3675]$,
with mean TPI $= 0.3444 \pm 0.0101$ across 448 distinct values and
$n \in [19,\,214]$ (mean $39.8 \pm 15.1$). Every design falls in the Precarious
tier ($0.30 \leq \mathrm{TPI} < 0.70$), confirming that the AircraftVerse
parametric database produces a structurally homogeneous topology space bounded
well below the Critical and Collapse thresholds.
 
Of the 27,714 designs, 7,690 (27.7\%) satisfy simulation-level airworthiness
criteria. Among airworthy designs the mean TPI is 0.3466; among non-airworthy
designs it is 0.3436 ($\Delta\mu = +0.0031$). This negligible separation
establishes that TPI does not predict simulation-level airworthiness: designs
with higher structural precariousness fail physical simulation at the same rate
as those with lower precariousness.
 
\begin{figure*}[!htb]
  \centering
  \includegraphics[width=1\textwidth]{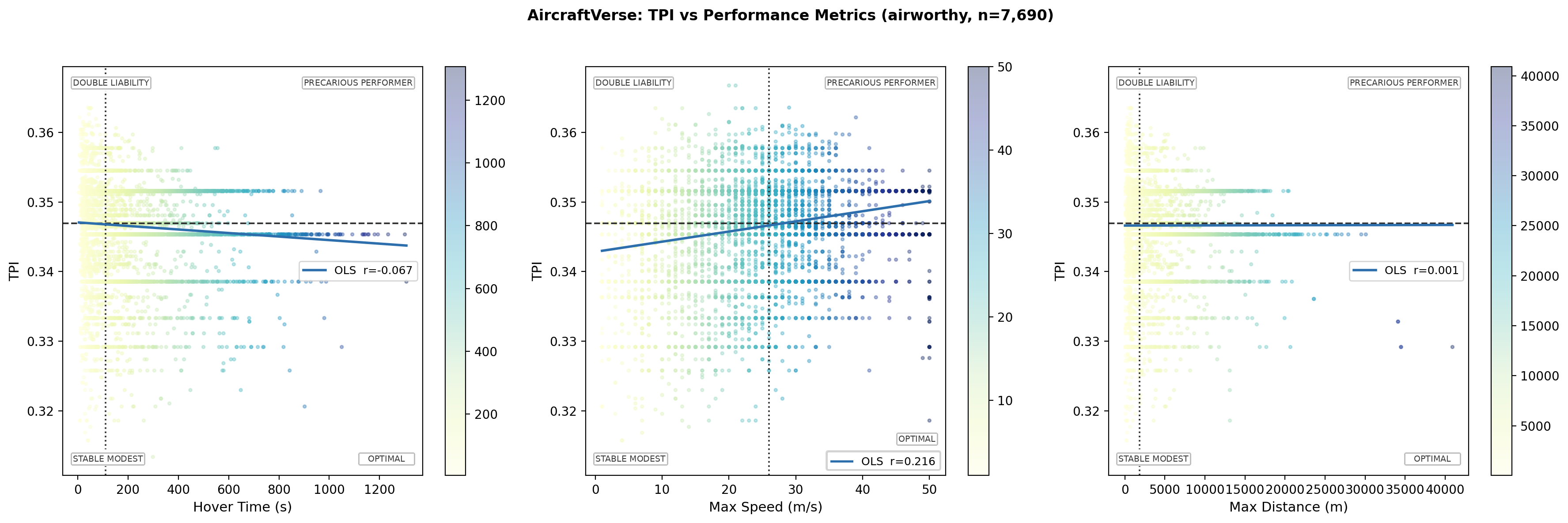}
  \caption{Quadrant analysis for the AircraftVerse airworthy subset
  ($n = 7{,}690$ designs, blue palette): TPI vs.\ (A)~hover time,
  (B)~maximum speed, and (C)~maximum range. Dashed lines mark dataset
  medians. Near-uniform quadrant occupancies and weak Pearson $r$ values
  confirm that TPI is orthogonal to all three performance dimensions.}
  \label{fig:quadrant_av}
\end{figure*}

Fig.~\ref{fig:quadrant_av} partitions the 7,690 airworthy designs by median TPI
(0.3470) against each of the three primary flight performance metrics.
The resulting quadrant occupancies---23.8\% Preferred, 26.2\% Precarious Performers (Caution), 21.1\%
Stable Modest (Reserve), and 28.9\% Double Liability---are approximately uniform, a direct indicator of
orthogonality. Here, orthogonal is used in the practical sense of weakly correlated, not zero
correlation. Pearson correlations quantify the same result:
$r(\mathrm{TPI},\,\text{hover}) = -0.067$,
$r(\mathrm{TPI},\,\text{speed}) = +0.216$,
$r(\mathrm{TPI},\,\text{dist}) = +0.001$.
Performance-based screening provides no information about structural fragility,
and TPI provides no information about nominal flight performance.
 
\subsection{GA-Optimized Dataset}
\label{sec:ga-results}
 
\subsubsection{TPI Distribution and Topological Convergence}
 
\begin{figure*}[!htb]
  \centering
  \includegraphics[width=\textwidth]{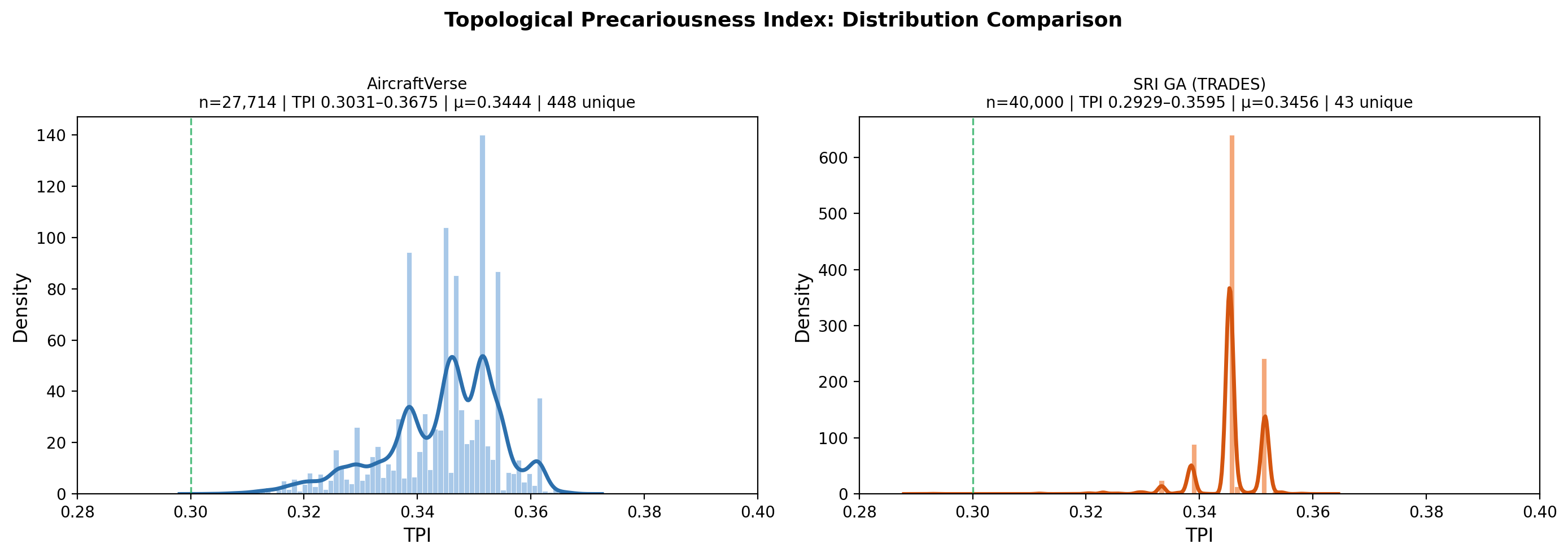}
  \caption{TPI distribution comparison: AircraftVerse (left/blue, $n = 27{,}714$ designs, 448 unique values) and GA (right/orange, $n = 40{,}000$ designs,
  49 unique values). The GA generated design is
  sharply peaked at TPI~$= 0.3443$ due to evolutionary convergence; AircraftVerse
  exhibits a broader, more exploratory distribution. The dashed line marks the
  Preservation/Precarious boundary at TPI $= 0.30$.}
  \label{fig:tpidist}
\end{figure*}

Applying Eqs.~\eqref{eq:n}--\eqref{eq:edges} to all 40,000 GA-optimized designs
yields TPI values spanning $[0.2929,\,0.3651]$ with mean TPI $= 0.3443 \pm 0.0074$.
Only 49 unique TPI values are observed (Fig.~\ref{fig:tpidist}), versus 448 in
AircraftVerse, despite an $n$ range of $[27,\,337]$ (mean $38.6 \pm 14.2$)
comparable to the AircraftVerse dataset. This concentration is a direct structural
signature of GA convergence: multi-objective optimization under mission-performance
pressure selects for a small number of dominant topological families rather than
exploring the full dataset.
 
Table~\ref{tab:topconfigs} lists the five most prevalent topological configurations,
accounting for 93.6\% of all designs. The dominant configuration---$n = 37$,
$m = 42$, $k_{\mathrm{motors}} = 6$, TPI $= 0.3453$---is the hexarotor PropArm
single-battery topology, present in 24,273 designs (60.7\%). Its near-exclusive
selection across 200 distinct mission specifications demonstrates that performance
pressure collapses topological diversity: 200 mission profiles converge to
effectively five structural families. Of the 40,000 designs, 39,979 (99.95\%)
classify in the Precarious tier and the remaining 21 (0.05\%) in the Preservation
tier; the universal Precarious classification reflects the near-tree topology
constraint imposed by Eq.~\eqref{eq:edges}.
 
\begin{table}[h]
\centering
\caption{Five most prevalent topological configurations in the GA dataset
($N = 40{,}000$). Together they account for 93.6\% of all designs.}
\label{tab:topconfigs}
\small
\begin{tabular}{rrrcrr}
\toprule
$n$ & $m$ & $k$ & TPI & Count & \%\\
\midrule
37 & 42 & 6 & 0.3453 & 24,273 & 60.7\\
38 & 44 & 6 & 0.3516 &  9,083 & 22.7\\
29 & 32 & 4 & 0.3386 &  3,031 &  7.6\\
49 & 54 & 6 & 0.3333 &    517 &  1.3\\
30 & 34 & 4 & 0.3470 &    511 &  1.3\\
\bottomrule
\end{tabular}
\end{table}
 
\subsubsection{Second-Stage Quadrant Discrimination}
 
\begin{figure*}[!htb]
  \centering
  \includegraphics[width=1\textwidth]{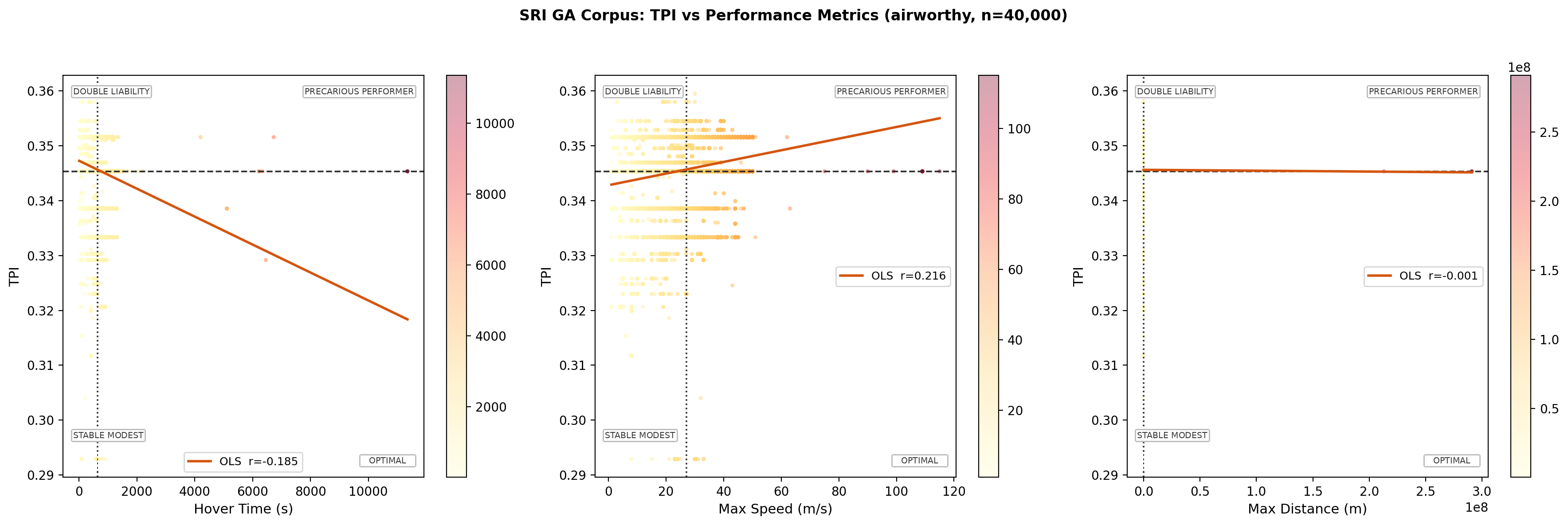}
  \caption{Quadrant analysis for the GA dataset ($n = 40{,}000$ designs, orange
  palette): TPI vs.\ (A)~hover time, (B)~maximum speed, and (C)~maximum range.
  Dashed lines mark dataset medians; colour encodes performance value.
  Weak Pearson $r$ across all three panels motivates the composite-score
  quadrant of Table~\ref{tab:quadrant}.}
  \label{fig:quadrant_ga}
\end{figure*}

Partitioning the 40,000 designs by the dataset median TPI (0.3453) and median
composite performance score yields the four-quadrant screening summarized in
Table~\ref{tab:quadrant} and Fig.~\ref{fig:quadrant_ga}. The Preferred quadrant
(low TPI, high performance) contains 15,118 designs (37.8\%). The Precarious
Performer quadrant (high TPI, high performance) contains 4,883 designs (12.2\%):
these are the primary architectural screening output---performance optimization
retains them, yet each carries above-median structural precariousness while a
safer design of comparable performance exists in the Preferred quadrant. The
Double Liability quadrant (13.5\%) contains designs eliminable on both structural
and performance grounds. Pearson correlations between TPI and individual metrics
remain weak:
$r(\mathrm{TPI},\,\text{hover}) = -0.124$,
$r(\mathrm{TPI},\,\text{speed}) = +0.209$,
$r(\mathrm{TPI},\,\text{dist}) = +0.000$,
confirming structural orthogonality to all optimized performance dimensions.
 
\begin{table}[h]
\centering
\caption{Quadrant partition of the GA dataset ($N = 40{,}000$ designs)
by TPI and composite performance score (split at dataset medians).}
\label{tab:quadrant}
\small
\begin{tabular}{llrr}
\toprule
\textbf{Quadrant} & \textbf{TPI / Perf.} & \textbf{Count} & \textbf{\%}\\
\midrule
Optimal (Preferred)            & Low / High  & 15,118 & 37.8\\
Precarious Performer & High / High &  4,883 & 12.2\\
Stable Modest   & Low / Low   & 14,581 & 36.5\\
Double Liability     & High / Low  &  5,418 & 13.5\\
\bottomrule
\end{tabular}
\end{table}
 
\subsection{Cross-Dataset Structural Comparison}
\label{sec:cross-dataset}
 
\begin{figure*}[!htb]
  \centering
  \includegraphics[width=0.88\textwidth]{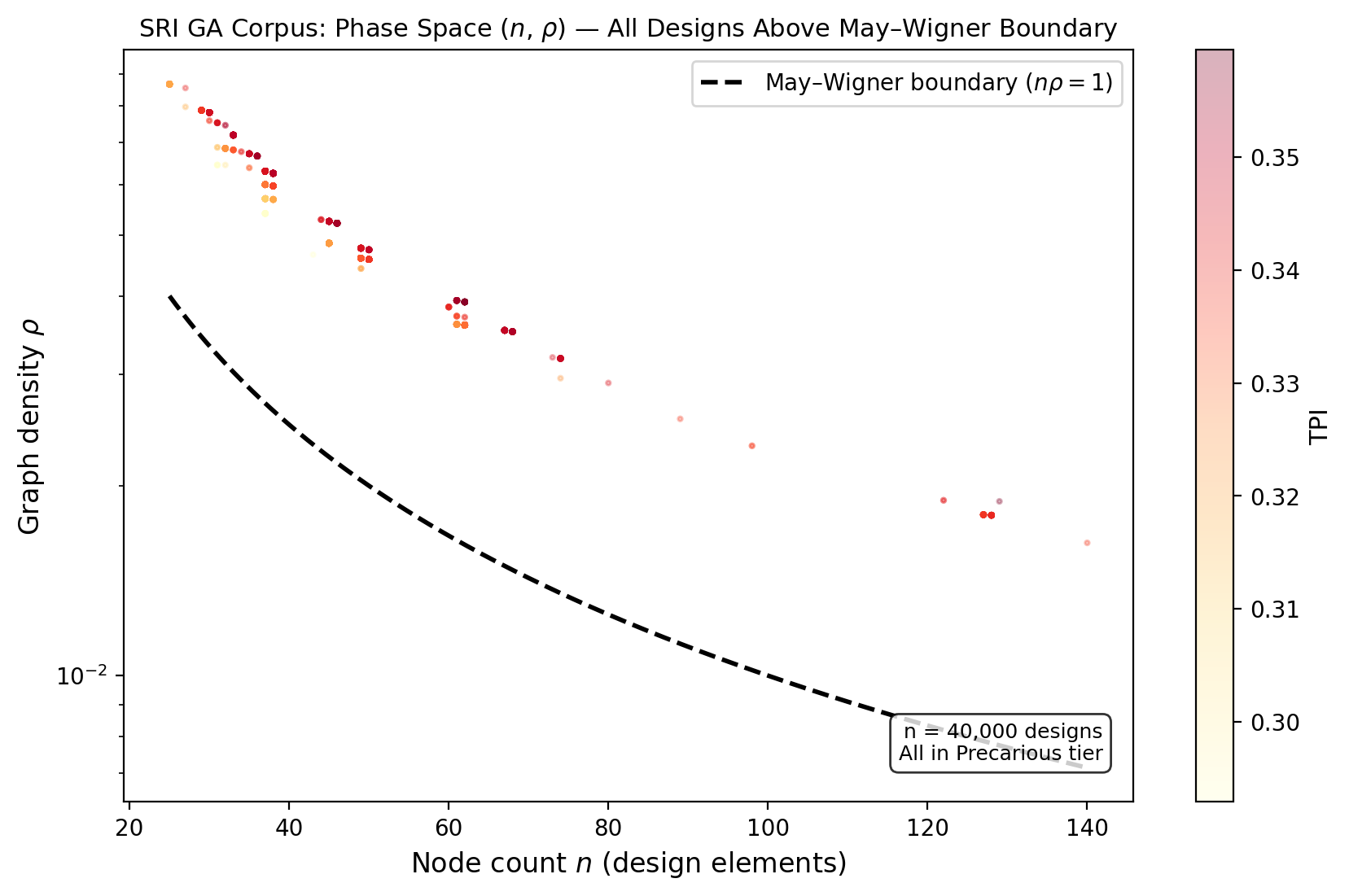}
  \caption{May--Wigner phase space: graph density $\rho$ vs.\ node count $n$,
  colored by TPI. The dashed curve marks the stability boundary $\rho = 1/n$;
  all designs from both datasets lie above it. Discrete vertical bands in the
  GA generated dataset confirm the 49 distinct topological families produced by
  evolutionary convergence.}
  \label{fig:phasespace}
\end{figure*}

Fig.~\ref{fig:phasespace} plots designs from both datasets in the $(n,\,\rho)$
phase space. Both populations lie above the May--Wigner stability boundary
$\rho = 1/n$ and align with the analytical curves
$\mathrm{TPI}(n,\rho) = 1 - 1/\sqrt{n\rho}$. The discrete vertical bands in the
GA population confirm its 49 topological families, while the AircraftVerse
population fills the same region more continuously, reflecting broader
design-database exploration.
 
\begin{figure*}[!htb]
  \centering
  \includegraphics[width=0.88\textwidth]{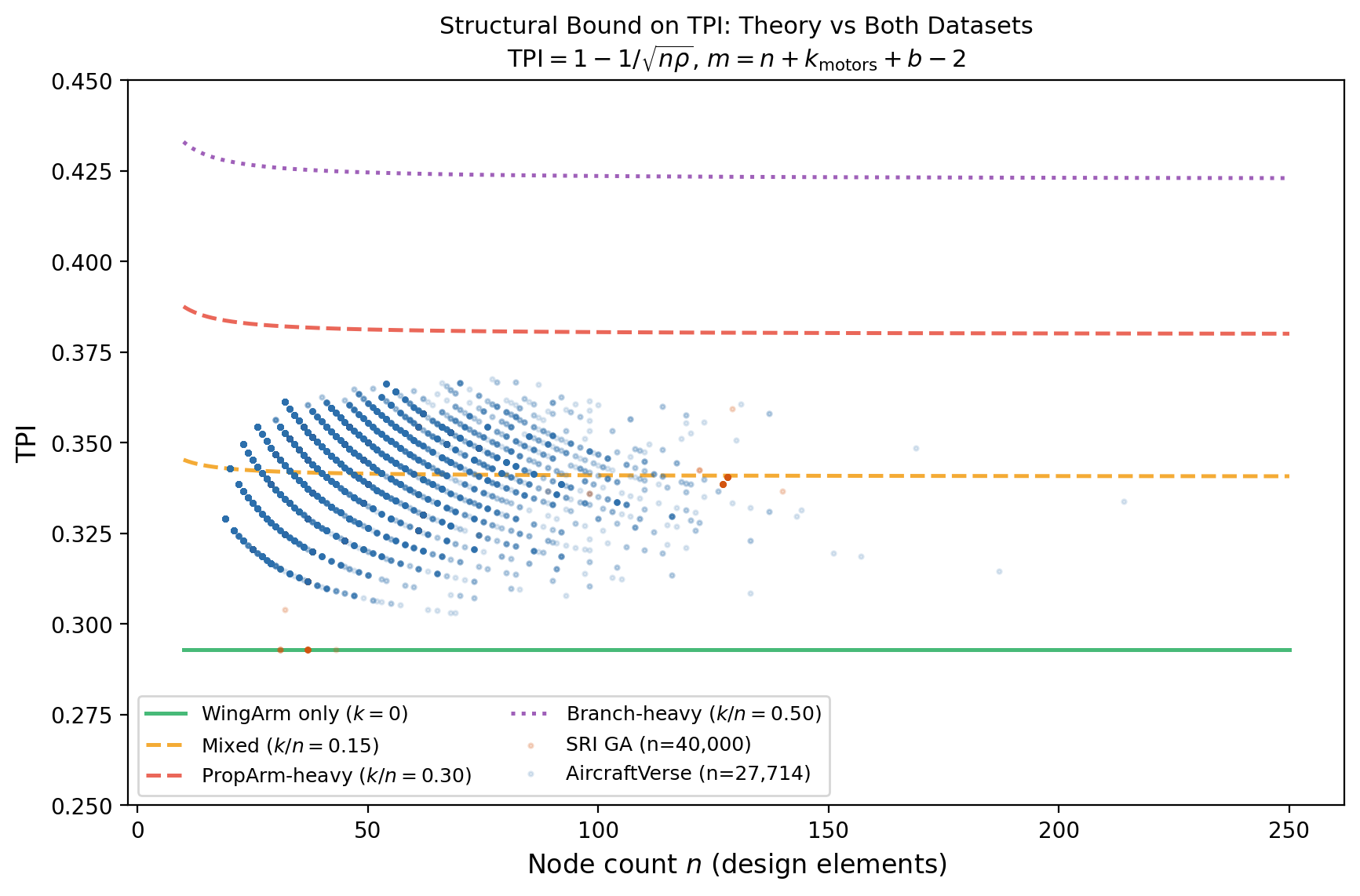}
  \caption{Structural bound on TPI. Theoretical curves show TPI vs.\ $n$ for
  representative motor-to-node ratios derived from Eq.~\eqref{eq:nrho}.
  GA designs (orange) and AircraftVerse designs (blue) lie within the predicted
  envelope. No design from either dataset violates the analytical bound.}
  \label{fig:mathbound}
\end{figure*}

The shared confinement of both datasets to $\mathrm{TPI} \in [0.2929,\,0.37]$
follows analytically from Eq.~\eqref{eq:edges}:
\begin{equation}
  n\rho = \frac{2m}{n-1} = \frac{2(n + k_{\mathrm{motors}} + b - 2)}{n-1}.
  \label{eq:nrho}
\end{equation}
Since $k_{\mathrm{motors}} \geq 0$ and $b \geq 1$, $n\rho \geq 2.0$, bounding
TPI below by $1 - 1/\sqrt{2} \approx 0.2929$. For finite $n$, $n\rho$ is
bounded above by approximately 2.5 for any physically realizable configuration,
placing an effective ceiling near 0.37. Fig.~\ref{fig:mathbound} confirms that
designs from both datasets lie within the theoretical envelope. The TPI band is
therefore a structural property of this design space, not a dataset artifact:
any design generated within the AircraftVerse parametric space must satisfy
$\mathrm{TPI} \in [0.2929,\,0.37]$, irrespective of the generation procedure.
 
\begin{figure*}[!htb]
  \centering
  \includegraphics[width=0.70\textwidth]{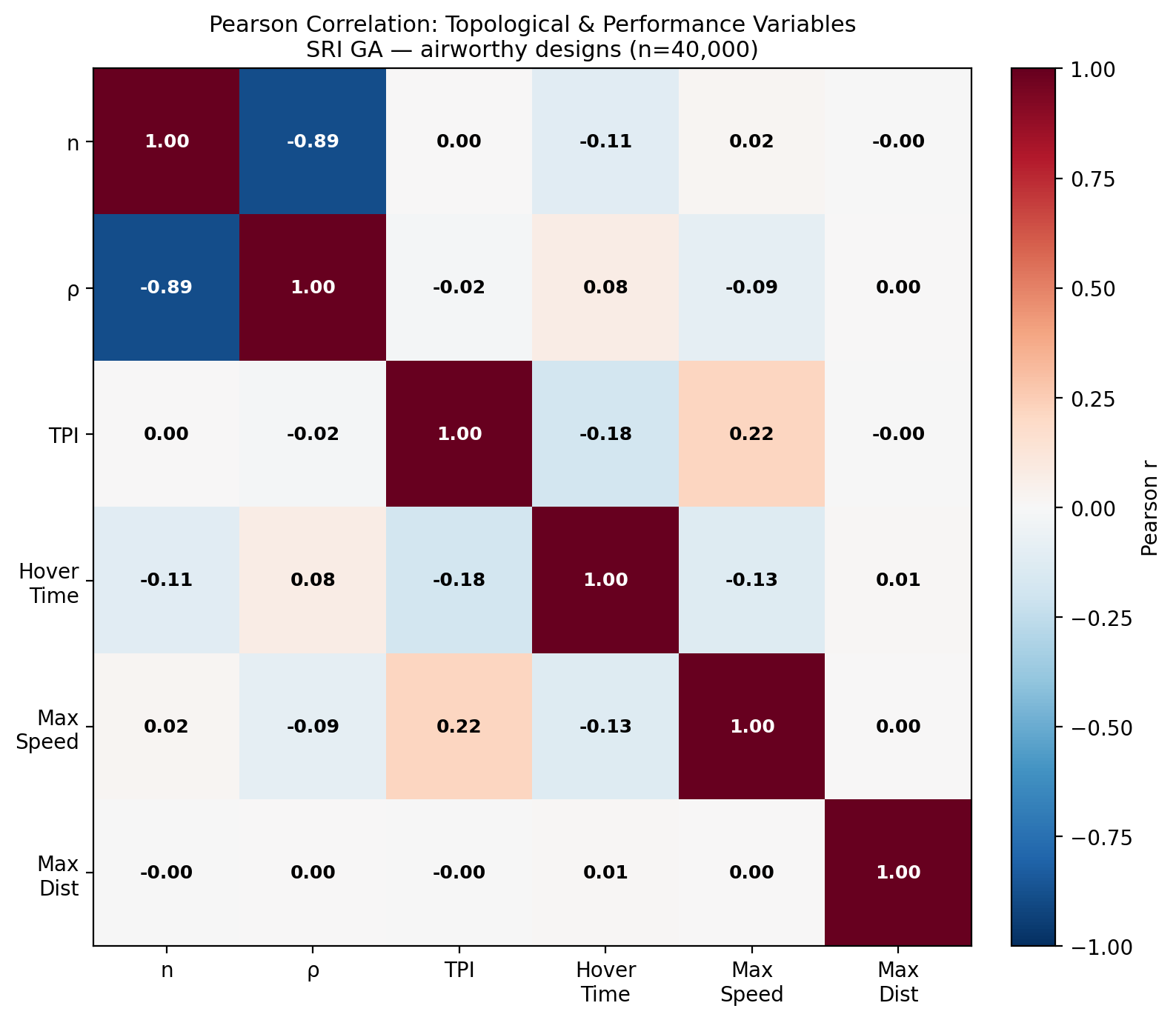}
  \caption{Pearson correlation heatmap for GA designs ($n = 40{,}000$).
  TPI correlates strongly with structural quantities $\rho$ and $n$ (by
  construction) but exhibits near-zero correlation with hover time, maximum speed,
  and maximum range, confirming that TPI-based screening is informationally
  independent from performance-based optimization.}
  \label{fig:corrmatrix}
\end{figure*}

Fig.~\ref{fig:corrmatrix} shows the Pearson correlation heatmap between TPI,
structural parameters ($n$, $\rho$, $k_{\mathrm{motors}}$), and flight performance
metrics for the GA datasets. TPI correlates strongly with $\rho$ and $n$ by
construction (Eq.~\eqref{eq:tpi}), yet exhibits near-zero correlation with all
performance outcomes. This confirms that TPI-based fragility screening and
performance-based optimization occupy orthogonal information dimensions, supporting
TPI as an independent second-stage design filter.
 
% =============================================================================
\section{Discussion}
\label{sec:discussion}
% =============================================================================
 
\subsection{Structural Determinism in Near-Tree UAV Design}
 
The finding that 99.95\% of GA-optimized designs classify in the Precarious tier
is not evidence of pathological fragility; rather, it reflects a fundamental
structural property of the near-tree topology class. The Precarious threshold at
TPI $= 0.30$ is a modeling parameter corresponding to $\sigma_{\mathrm{critical}}
= 0.70$; because the motor and battery connections in Eq.~\ref{eq:edges} keep $n\rho$ above 2.04
in nearly all designs of this class, TPI lies above the
Preservation/Precarious boundary.
Dataset-level precariousness is therefore a consequence of the topology class, not
of individual design choices.
 
The topological convergence of the GA dataset---60.7\% of 40,000 designs sharing a
single $(n = 37, m = 42)$ configuration---makes this structural determinism
particularly visible. GA optimization under mission-performance pressure does not
select for topological diversity; it selects for configurations that maximize the
performance-to-complexity ratio. The hexarotor PropArm architecture dominates because
it provides the highest performance-per-node for the hover-heavy mission space, not
because it is topologically preferable. This result implies that lowering the dataset-level TPI requires structural
changes to the design space, such as fewer cross-connections between
subsystems, rather than individual design tuning.
 
\subsection{Topological Precariousness as an Independent Design Criterion}
 
The near-zero correlations between TPI and performance ($|r| \leq 0.22$ across all
metrics and both datasets) establish the operational significance of TPI as a second-stage
screening criterion. If TPI were correlated with performance, performance-based
screening would already implicitly select against structurally fragile designs. The
observed orthogonality means that the Pareto front of high-performing designs
contains both lower-TPI and higher-TPI candidates (15,118 and 4,883 designs,
respectively). The 4,883 Precarious Performer designs in the GA dataset, all
of which pass full performance evaluation---are invisible to performance-based
methods alone. TPI is the only operationally tractable signal that distinguishes
them from Preferred designs at screening time, before the cost of integration
testing or operational validation is incurred.
 
The weak positive correlation between TPI and maximum speed ($r = +0.209$) is the
only systematic coupling between topological structure and performance observed in
either dataset. Faster designs tend to have slightly more complex arm structures
(larger $n$), which produces marginally higher TPI. The effect is small and
insufficient to make performance screening a proxy for structural screening.
 
\subsection{Limitations and Extensions}
 
The TPI analysis in this paper is restricted to the physical connectivity layer of
the interface graph. No energy, signal, or thermal coupling data are incorporated.
Consequently, TPI values are lower bounds on the true architectural precariousness.
The AFM formulation in Eq.~\eqref{eq:agg-laplacian} provides the theoretical
framework for incorporating multiple coupling layers, and its application to
AircraftVerse designs with electrical and control flow data is expected to reveal
precariousness variation currently invisible to the single-layer formulation.
 
The May--Wigner criterion is a first-order approximation applicable to random
dynamical systems with independently drawn interaction coefficients. TPI should
therefore be interpreted as a structural proximity measure---a design with
TPI $= 0.35$ has consumed 35\% of the critical coupling budget---rather than a
quantitative stability prediction. The practical value of TPI lies in its ability
to rank designs by precariousness, partition tradespaces into structural risk tiers,
and identify screening targets at negligible computational cost relative to
full-physics simulation.

TPI depends only on node and edge counts. Other network-based measures of
structural complexity have been proposed for engineered
systems~\cite{sinha2013network}. In a study of requirements networks,
density-based metrics did not predict integration effort, whereas spectral
measures did~\cite{vierlboeck2026measuring}. TPI addresses a different
quantity, namely proximity to a stability threshold, and a comparison with
these measures is left for future work.

% =============================================================================
\section{Conclusions}
% =============================================================================
 
This paper introduced the Topological Precariousness Index as a computable,
topology-only measure of architectural fragility grounded in the May--Wigner
stability criterion, and demonstrated its application as a second-stage discriminator
in UAV design tradespace workflows. The central empirical result is that TPI is
orthogonal to nominal performance: across both 40,000 GA-optimized designs and 27,714 AircraftVerse designs, Pearson correlations between TPI and all performance metrics
satisfy $|r| \leq 0.22$. A performance-based screening pass provides no information
about structural precariousness, and a TPI screening pass provides no information
about performance. Both criteria are structurally independent, and both are required
for a complete architectural assessment.
 
The application to the GA dataset produced three operationally actionable findings.
First, 99.95\% of designs occupy the Precarious tier, a dataset-level result that
reflects the structural constraints of the AircraftVerse dataset (Eq.~\ref{eq:edges})
rather than individual design choices. Second, the dataset exhibits extreme topological
concentration: 60.7\% of all 40,000 designs share a single $(n = 37, m = 42)$
configuration, the structural signature of GA convergence under mission-performance
pressure. Third, quadrant analysis identifies 4,883 Precarious Performer designs
(12.2\% of the dataset) as the primary architectural screening targets---designs that
pass all performance gates but carry above-median structural precariousness invisible
to conventional evaluation.
 
The confinement of both datasets to the TPI band $[0.2929,\,0.37]$ is a necessary
consequence of the near-tree topology shared by all AircraftVerse-domain UAV designs,
arising from the edge identity $m = n + k_{\mathrm{motors}} + b - 2$.
Lowering dataset-level TPI requires structural changes to the design space, such as fewer cross-connections between subsystems, rather than individual
design tuning. Future work will extend TPI to the full multi-layer Architectural
Flow Multiplex incorporating electrical, thermal, and control coupling layers, and
will investigate TPI-aware fitness functions that penalize structural precariousness
directly within the GA design optimization loop.

% ---- Acknowledgments --------------------------------------------------------
\section*{Acknowledgments}
This material is based upon work supported by the Defense Advanced Research Projects Agency (DARPA) under Contract No. HR0011-25-3-0163. Any opinions, findings and conclusions or recommendations expressed in this material are those of the author(s) and do not necessarily reflect the views of DARPA.

\section*{Distribution Statement}
Distribution Statement "A" (Approved for Public Release, Distribution Unlimited)
% =============================================================================
% References
% =============================================================================
\bibliographystyle{IEEEtran}
\bibliography{main}

\end{document}